# Bridging buildings and vehicles: Quality-compatible secondary steel circulation across Chinese provinces for steel decarbonization

Junhong Liu [1], Minda Ma [1 *, 2, 3], Kairui You [4 *], Nan Zhou [5 *]

1. School of Architecture and Urban Planning, Chongqing University, Chongqing 400045, P.R. China
2. Joint International Research Laboratory of Green Buildings and Built Environments (Ministry of Education), Chongqing University, Chongqing, 400045, China
3. National Centre for International Research of Low-carbon and Green Buildings (Ministry of Science and Technology), Chongqing University, Chongqing, 400045, China
4. The Center for Energy & Environmental Policy Research, Beijing Institute of Technology, Beijing 100081, P.R. China
5. Energy and Resources Group, University of California, Berkeley, CA 94720, United States

- Corresponding author 1: Dr. Minda Ma, Email: minda.ma@cqu.edu.cn

  Homepage: https://globe2060.org/MindaMa/

  Corresponding author 2: Dr. Kairui You, Email: youkairui@bit.edu.cn

  Homepage: https://scholar.google.com/citations?user=ww_TRC8AAAAJ&hl=zh-CN&oi=ao

  Corresponding author 3: Dr. Nan Zhou, Email: nzhou@berkeley.edu

  Homepage: https://erg.berkeley.edu/people/nan-zhou

- Lead contact:

  Dr. Minda Ma, Email: minda.ma@cqu.edu.cn

# GRAPHICAL ABSTRACT

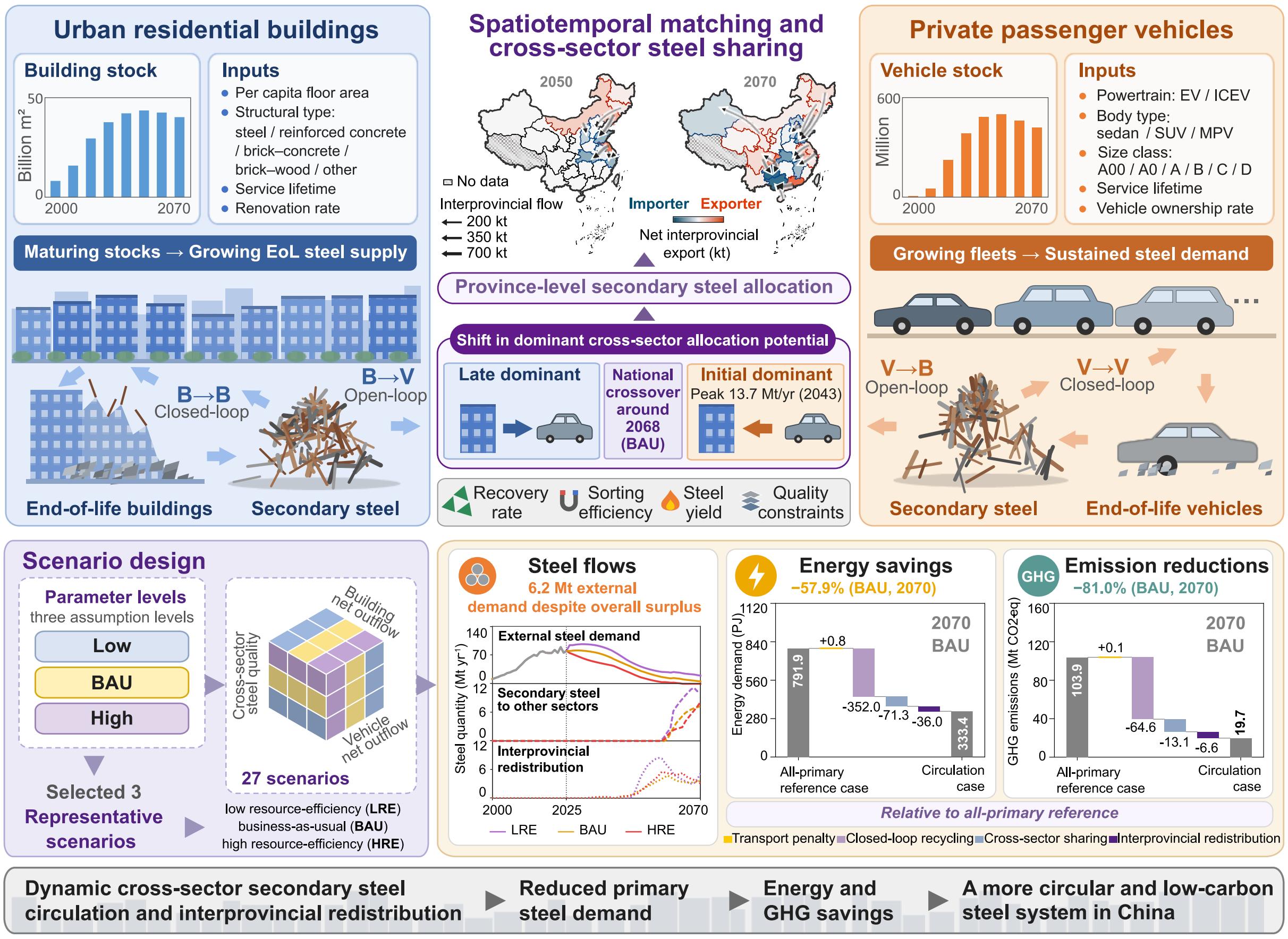

**Graphical abstract.** Dynamic secondary steel recovery and allocation between China’s urban residential building and private passenger vehicle sectors from 2000 to 2070, integrating closed-loop recycling, cross-sector allocation, and interprovincial redistribution, together with the associated energy savings and greenhouse gas emission reductions.

# HIGHLIGHTS

- V–B steel allocation potential peaks at 13.7 Mt/yr in 2043; B–V dominates nationally around 2068 (BAU).
- Interprovincial redistribution cuts 2070 external steel dependence from 18.6% to 11.8%.
- Despite a 0.9 Mt secondary steel surplus, 6.2 Mt external steel remains necessary in 2070.
- Secondary steel circulation cuts 2070 energy use by 44.0–65.7% and GHG emissions by 61.7–91.9%.
- The first province-resolved framework offers a transferable paradigm for steel circularity.

# eTOC

As China’s building stocks mature and release more end-of-life steel, continued growth in vehicle stocks sustains steel demand, creating cross-sector circulation opportunities. Using a province-resolved framework covering 30 provinces and 27 scenarios, Liu et al. assess quality-compatible steel circulation between urban residential buildings and private passenger vehicles from 2000 to 2070. Buildings shift from net sinks toward secondary steel suppliers while vehicles remain net sinks; together, these diverging trajectories shift the dominant direction of nationally aggregated cross-sector allocation potential from V–B to B–V around 2068 under BAU. Interprovincial redistribution cuts external steel dependence from 18.6% to 11.8%, while secondary steel circulation reduces energy demand and GHG emissions by 44.0–65.7% and 61.7–91.9%, respectively, relative to all-primary reference cases. The framework offers globally transferable insights for steel circularity and decarbonization.

# ABSTRACT

Effective secondary steel circulation is pivotal to decarbonizing steel in China. Maturing building stocks will increasingly release end-of-life steel, while continued growth in vehicle stocks sustains steel demand, creating cross-sector complementarity between building-derived secondary steel supply and sustained vehicle-sector steel demand. We present the first province-resolved assessment of quality-compatible secondary steel circulation between urban residential buildings and private passenger vehicles from 2000 to 2070. Under business-as-usual, buildings shift from a 61.8 Mt deficit to a 5.4 Mt surplus, while vehicles remain net sinks; together, these diverging trajectories shift the dominant direction of nationally aggregated cross-sector allocation potential from V–B to B–V around 2068. By 2070, interprovincial redistribution cuts external steel dependence from 18.6% to 11.8%, yet 6.2 Mt of external steel remains necessary even when secondary steel generation exceeds demand. Circulation reduces final energy demand by 44.0–65.7% and greenhouse gas emissions by 61.7–91.9% relative to the corresponding all-primary reference cases, with closed-loop recycling contributing most. The findings emphasize quality-compatible allocation and interprovincial coordination and offer globally relevant insights for steel decarbonization.

# KEYWORDS

# BROADER CONTEXT

China’s transition toward a more circular steel system depends not only on how much end-of-life steel becomes available, but also on whether it can be matched with compatible demand across sectors and regions. This challenge is particularly relevant to buildings and passenger vehicles. China’s maturing building stock is entering a stage of declining new construction and increasing demolition, gradually releasing large quantities of end-of-life steel, while continued growth and replacement of private passenger vehicles sustain substantial steel demand. These contrasting stock dynamics create cross-sector complementarity, allowing building-derived secondary steel to increasingly offset vehicle-sector demand as the two sectors’ material cycles evolve asynchronously. We develop a province-resolved, scenario-based framework coupling urban residential buildings and private passenger vehicles across 30 provinces from 2000 to 2070 under 27 scenarios. The results show that sectoral roles are dynamic: buildings shift from secondary steel sinks toward suppliers while vehicles remain net sinks; together, these diverging trajectories shift the dominant direction of nationally aggregated cross-sector allocation potential from V–B to B–V around 2068 under BAU. Interprovincial redistribution further alleviates spatial mismatches and reduces external steel dependence, yet aggregate secondary steel abundance does not ensure circular self-sufficiency without quality-compatible and spatially matched demand. Secondary steel circulation also delivers substantial energy and climate benefits by substituting scrap-based steel for more energy- and emission-intensive primary production. These benefits depend on closed-loop and cross-sector utilization, quality compatibility, regional allocation, and electricity decarbonization. The study therefore connects material circularity with primary steel substitution, energy savings, and GHG mitigation, while providing a transferable framework for coordinating sectoral and spatial steel circulation in both mature and rapidly industrializing economies.

# INTRODUCTION

## Background

Steelmaking is among the most energy- and emission-intensive industrial activities,[1] and its environmental burden varies substantially across production routes. This variation stems from fundamentally different processes: primary steel produced through the blast furnace–basic oxygen furnace (BF–BOF) route requires carbon-intensive iron-ore reduction, whereas secondary steel is produced via the scrap-based electric arc furnace (EAF) route, which largely avoids iron-ore reduction.[2] Compared with BF–BOF primary steelmaking, scrap-based EAF steelmaking generally requires less energy and generates fewer greenhouse gas (GHG) emissions, although its emission advantage varies with grid carbon intensity.[3] Effective secondary steel circulation is therefore particularly important in China, the world’s largest steel producer and consumer.[4] This priority is also reflected in China’s 15th Five-Year Plan[i], which emphasizes scrap utilization, value-chain coordination, and life-cycle decarbonization. Realizing the decarbonization potential of secondary steel requires end-of-life (EoL) steel to be recovered, converted into usable secondary steel, and matched with technically compatible demand.

The challenge of matching secondary steel supply with compatible demand is particularly evident in China’s residential building and automobile sectors, which account for 39.6% and 5.0% of national steel consumption, respectively.[5] Urban residential buildings have accumulated a large in-use steel stock, but demand for new construction is expected to decline as urbanization matures.[6,7] By contrast, rising household incomes and continued motorization are expected to sustain growth in the private passenger vehicle stock.[8] These diverging stock dynamics are compounded by differences in product lifetimes: buildings retain steel for several decades and release it gradually at end of life,[9] whereas passenger vehicles have shorter service lives and more frequent replacement.[10] These asynchronous stock transitions create potential complementarity between increasing building-derived secondary steel supply and sustained vehicle-sector steel demand, while the scale and direction of cross-sector circulation depend on quality compatibility and spatial matching.

[i] https://www.gov.cn/yaowen/liebiao/202603/content_7062633.htm

## Literature review and research gap

Research on material circularity increasingly connects material flows with energy-transition analysis, although recycling and remanufacturing remain poorly represented in energy-system models.[11] Empirical studies have quantified secondary-resource availability in buildings,[12] infrastructure,[13] and energy technologies,[14] examined material exchanges involving aluminum,[15] cement,[16] plastic,[17] and energy systems,[18] and mapped scrap and waste flows.[19,20] Life-cycle studies have further assessed the energy and GHG effects of circularity strategies.[21] Together, this literature identifies timing, spatial distribution, and technical compatibility as critical dimensions of circularity, but rarely integrates them across product systems.

Steel research has begun to address this integration gap by moving from sector-specific analyses toward coupled material cycles. A United Kingdom study has shown that scrap-based steelmaking alters linkages between steel and cement,[22] while the MaTrace model has revealed that EoL vehicle steel may flow into buildings and infrastructure because of processing losses and quality degradation.[23] A global analysis has assessed efficiency strategies for buildings and vehicles but has modeled them separately.[24] A European Union study has subsequently coupled the two cycles, showing that higher-quality vehicle scrap strengthens automotive closed-loop recycling while reducing supply to buildings.[25] **However,** existing studies have yet to jointly examine how asynchronous stock turnover reshapes sectoral supplier–recipient roles, how directional quality compatibility and interprovincial mismatches constrain effective secondary steel utilization, and how the resulting primary steel substitution affects energy use and GHG emissions in China.

## Objectives and novelty

China provides a consequential case for examining cross-sector steel circulation because it combines an exceptionally large urban residential building stock[26] with the world’s largest and rapidly expanding passenger vehicle market.[27] **To address these gaps, we develop a province-resolved** **dynamic material flow framework that couples the urban residential building and private passenger vehicle sectors across 30 provincial-level regions (hereafter provinces) in China.** By integrating stock evolution, EoL steel generation, quality-constrained recycling, cross-sector allocation, and interprovincial redistribution, we quantify the technically feasible secondary steel allocation potential from 2000 to 2070 under 27 scenarios and assess its implications for primary steel substitution, energy use, and GHG emissions. The analysis addresses three questions:

- How do asynchronous stock transitions reshape sectoral steel balances and cross-sector allocation directions?
- How do quality compatibility and interprovincial mismatches affect secondary steel utilization and external steel dependence?
- What reductions in energy demand and GHG emissions can secondary steel circulation achieve relative to the corresponding all-primary reference cases?

Figure 1 summarizes the analytical framework linking dynamic stock–flow modeling, quality-constrained secondary steel allocation, and energy and GHG assessment. For the first question, we integrate building structural types, vehicle characteristics, service lifetimes, and steel intensities to simulate the evolution of steel stocks, demand, and EoL flows, thereby identifying sectoral imbalances and shifts in supply and demand roles. For the second question, we incorporate secondary steel recovery, directional quality constraints, closed-loop recycling, cross-sector sharing, and interprovincial redistribution. We evaluate these circulation pathways under 27 integrated scenarios generated by combining three building-sector net secondary steel outflow trajectories (B1–B3), three vehicle-sector net secondary steel outflow trajectories (V1–V3), and three secondary steel quality-compatibility levels (Q1–Q3). Three representative scenarios are selected for detailed comparison: low resource-efficiency (LRE; B1V1Q1), business-as-usual (BAU; B2V2Q2), and high resource-efficiency (HRE; B3V3Q3). For the third question, we link the resulting steel flows to energy and GHG accounting for steel production and additional interprovincial transportation, quantifying primary steel substitution and the associated energy savings and emission reductions. Full methodological details are provided in the Experimental Procedures and Supplemental Information.

**The principal innovation of this study lies in establishing a transferable framework that resolves when, where, and in which applications secondary steel can substitute for primary steel as supply and quality-compatible demand diverge across sectors, regions, and time.** The framework yields two conceptual advances. **First,** asynchronous stock maturation can shift buildings from net sinks to secondary steel suppliers while vehicles remain net sinks, potentially shifting the dominant direction of cross-sector allocation potential from vehicle-to-building (V–B) to building-to-vehicle (B–V). **Second,** aggregate secondary steel abundance does not ensure circular self-sufficiency when quality-compatible and spatially matched demand is lacking. By distinguishing effective circular utilization from scrap generation alone, our analysis connects secondary steel allocation with primary steel substitution, resource efficiency, energy savings, and GHG mitigation. The province-resolved results provide an analytical basis for coordinating recovery systems, secondary steelmaking capacity, and interprovincial allocation as material stocks mature. Although calibrated to China, the framework can be adapted to both developed economies managing mature material stocks and rapidly industrializing economies approaching large-scale product retirement. To our knowledge, this study provides the first province-resolved, scenario-based assessment of steel circulation between the building and vehicle sectors and its associated energy and GHG implications.

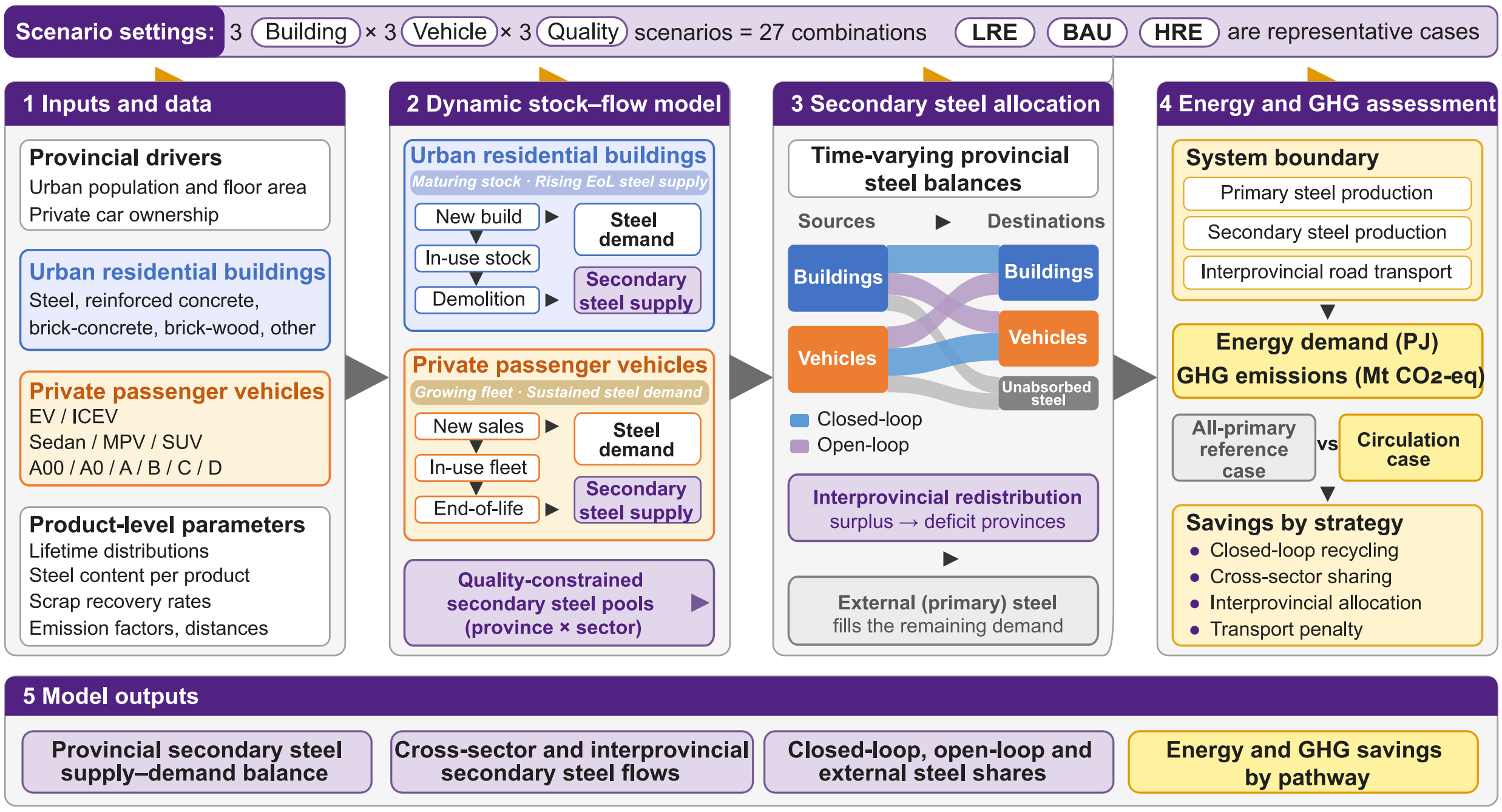

**Figure 1.** Analytical framework integrating dynamic stock–flow modeling, secondary steel circulation, and energy and GHG assessment in China’s urban residential building and private passenger vehicle sectors.

# RESULTS

Using the coupled building–vehicle framework, we quantify the evolution of national and provincial steel supply–demand imbalances and the resulting supplier and recipient roles of buildings and vehicles, and evaluate how quality-constrained cross-sector allocation and interprovincial redistribution affect secondary steel utilization and system-wide circularity under alternative scenarios.

## Sectoral steel balances and shifts in cross-sector allocation potential

Under the BAU scenario, we modeled steel stocks and flows in China’s urban residential buildings and private passenger vehicles across 30 provinces from 2000 to 2070, revealing pronounced differences in national steel balances, provincial patterns of secondary steel surplus and deficit, and the direction of cross-sector allocation (see Figure 2). Net balance is defined as usable secondary steel supply minus steel demand, with positive values indicating a potential surplus and negative values indicating a secondary steel deficit.

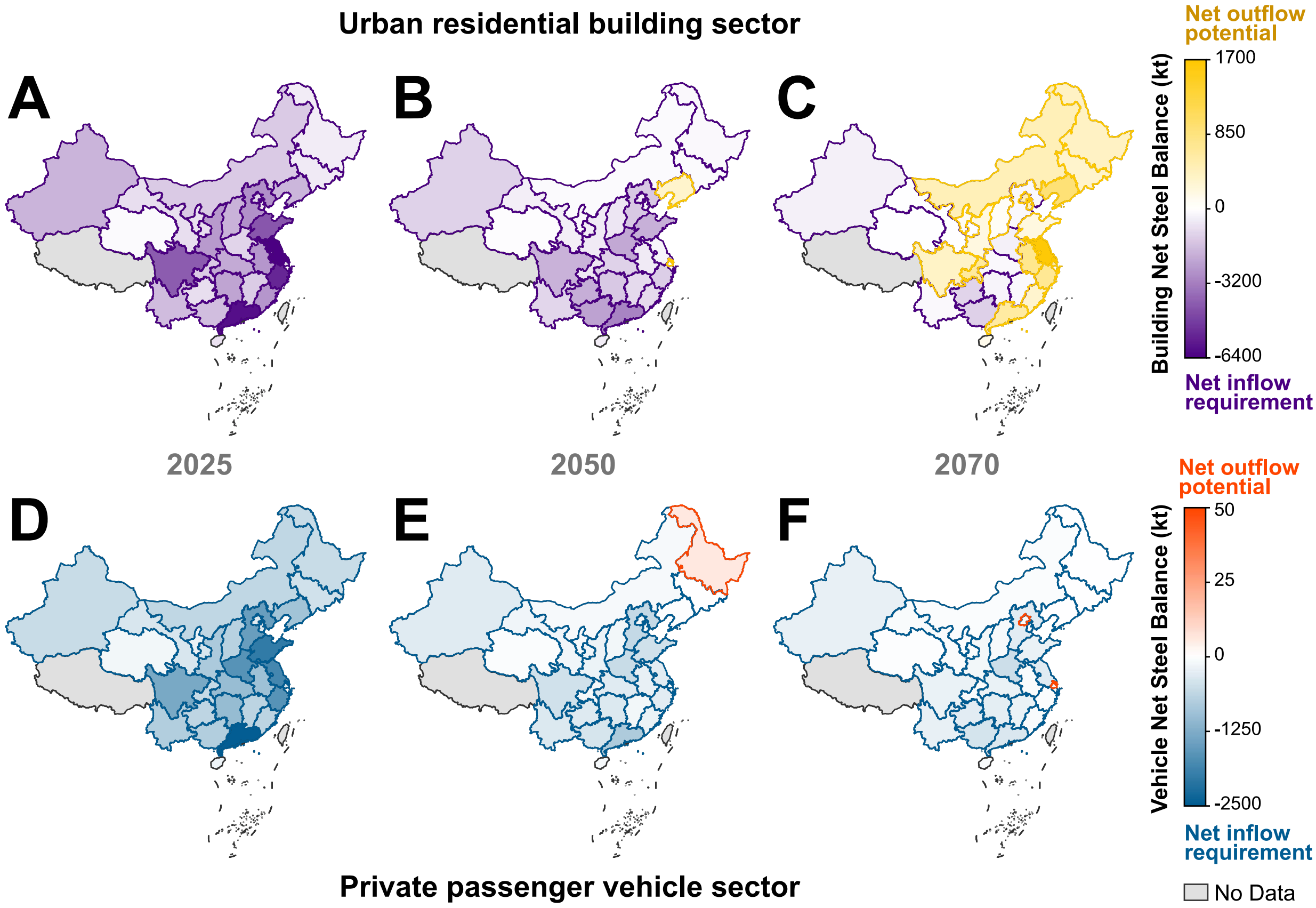

**Figure 2.** Provincial net steel balances between secondary steel supply and steel demand in China under the BAU scenario: (A–C) urban residential building sector in 2025, 2050, and 2070; and (D–F) private passenger vehicle sector in 2025, 2050, and 2070.

Regarding urban residential buildings (see Figures 2A–2C), the sector shifted from a nationwide steel sink toward a source of secondary steel. In 2025, all 30 provinces were net sinks, with a national net balance of −61.8 megatonnes (Mt), as steel inflow (66.8 Mt) far exceeded usable secondary steel supply (5.0 Mt). By 2050, the national deficit narrowed to −26.9 Mt, and a few provinces approached net outflow. By 2070, steel inflow fell to 19.5 Mt while secondary steel supply rose to 24.9 Mt, producing a national surplus of 5.4 Mt, with 19 of the 30 provinces becoming net suppliers. The annual national balance turned positive around 2065. For private passenger vehicles (see Figures 2D–2F), retirements grew rapidly and narrowed the gap between inflow and supply, yet the sector remained a net sink throughout the study period. The national deficit decreased from 25.8 Mt in 2025 (inflow 34.3 Mt versus supply 8.5 Mt) to 7.1 Mt in 2050 and 4.4 Mt in 2070, when inflow and supply were 32.6 Mt and 28.2 Mt, respectively. Almost all provinces remained net sinks even in 2070, with marginal surpluses in only a few. Rising retirements therefore raise the internal supply of secondary steel but do not generate a nationwide surplus comparable to that of buildings. The corresponding province-level trajectories of steel demand by source and secondary steel allocation by destination are presented for the building and vehicle sectors in Figures S1 and S2 of the Supplemental Information, respectively.

As the building sector shifted toward a surplus while the vehicle sector remained a net sink, the dominant direction of nationally aggregated cross-sector allocation potential shifted from V–B to B–V under BAU (see Figure S3). Here, cross-sector allocation potential refers to the sector-level potential estimated before accounting for province-level supply–demand matching and interprovincial redistribution. The national crossover year is defined as the first year in which B–V allocation potential exceeds V–B potential and remains higher through 2070. V–B allocation potential dominated for most of the study period and peaked at 13.7 Mt $yr^{-1}$ around 2043. B–V potential then increased and gradually converged with V–B, with provincial transitions occurring asynchronously between about 2047 and 2070. At the national level, this crossover occurred in 2068; by 2070, B–V potential reached approximately 3.8 Mt $yr^{-1}$, compared with 2.2 Mt $yr^{-1}$ for V–B.

## Interprovincial redistribution of secondary steel

Figure 3 illustrates how we assessed interprovincial redistribution of secondary steel under the BAU scenario and its contribution to system-wide circularity (see Supplemental Note S1). Redistribution flows (see Figures 3A and 3B) were determined by a three-stage lexicographic optimization that first maximized the amount of secondary steel utilized, then minimized the downcycling of remaining vehicle-grade secondary steel to building applications, and finally minimized national transport work (see Supplemental Note S2 and Supplemental Method S1). The resulting contribution to external steel dependence and to secondary steel outflows was then tracked from 2000 to 2070 (see Figures 3C and 3D).

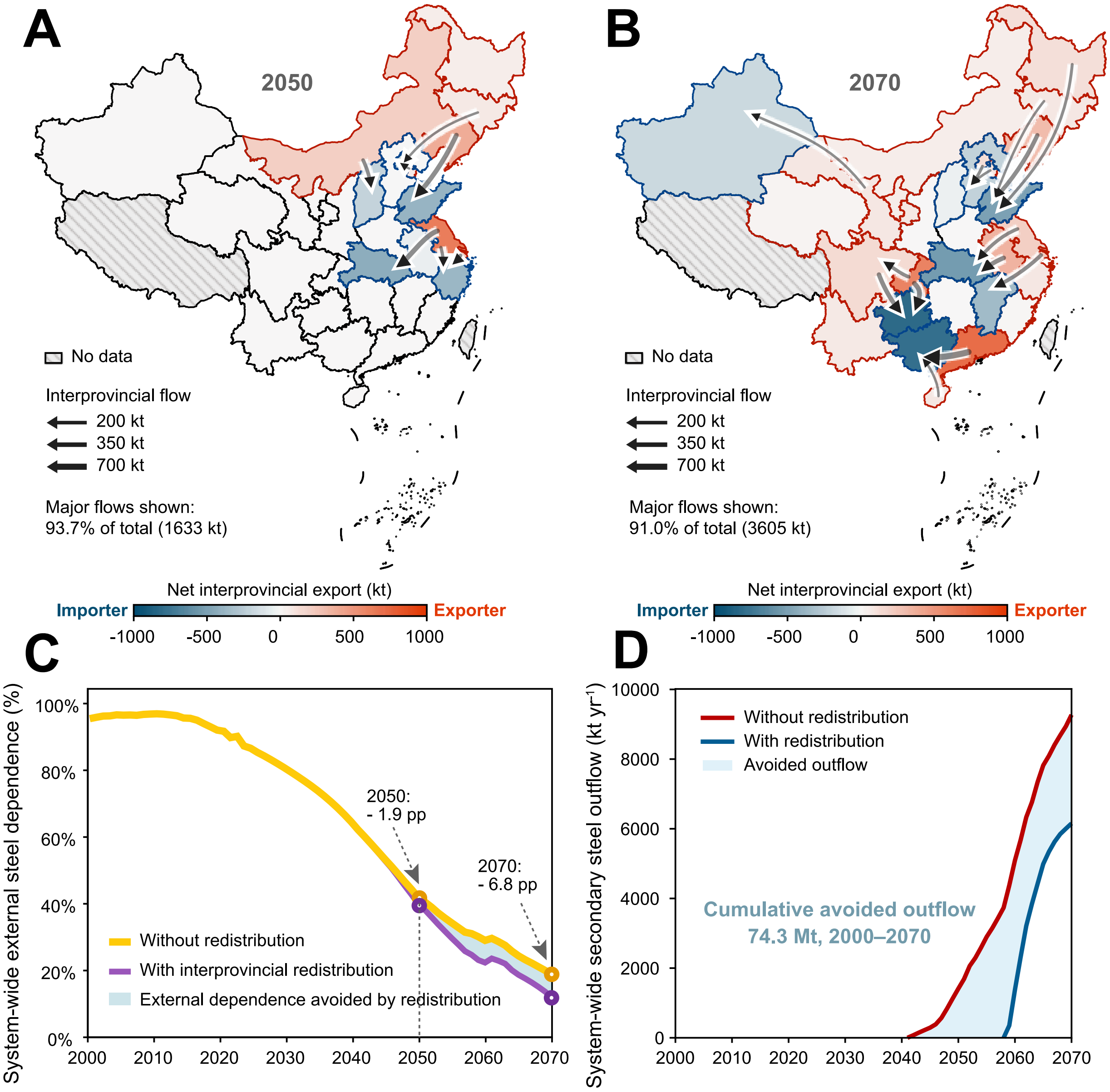

**Figure 3.** Interprovincial secondary steel redistribution and its contribution to system-wide circularity in China’s coupled building–vehicle system under the BAU scenario: (A) secondary steel redistribution in 2050; (B) secondary steel redistribution in 2070; (C) external steel dependence, 2000–2070; and (D) unabsorbed secondary steel outflows from the modeled system.

Modeled interprovincial redistribution potential first emerged in 2042, when the optimization allocated 0.08 Mt of vehicle-derived secondary steel from Liaoning to building demand in Jilin. Under the modeled allocation framework, up to 1.6 Mt could be redistributed through 10 routes in 2050 (Figure 3A), increasing to 3.6 Mt through 22 routes by 2070 (Figure 3B). This increase primarily reflected the widening geographic distribution of provincial surpluses, while deficits became concentrated in fewer provinces. The network also became less concentrated: the share of the five largest modeled redistribution routes declined from 85.2% of redistributed steel in 2050 to 58.0% in 2070, while the flow-weighted average distance rose only from 475 to 550 km. Its sectoral composition shifted as well. In 2050, all modeled interprovincial allocation was V–B. By 2070, B–V allocation accounted for 1.8 Mt (50.7%), compared with 1.5 Mt (41.6%) for V–B and 0.3 Mt (7.6%) for building-to-building (B–B), with interprovincial B–V allocation first exceeding V–B in 2069.

Despite the small quantities involved, modeled interprovincial redistribution contributed increasingly to system-wide circularity (see Figures 3C and 3D). In 2050, it accounted for 3.2% of the secondary steel retained within the coupled system and reduced external steel dependence from 42.0% to 40.1%. By 2070, its share rose to 7.9%, and interprovincial redistribution reduced external steel dependence from 18.6% (without redistribution) to 11.8% (with redistribution), a 36.9% reduction in the external steel requirement. Over 2000–2070, the modeled redistribution pathway could retain a cumulative 74.3 Mt of secondary steel within the coupled system. Through 2058, all secondary steel left after within-province allocation could be reabsorbed elsewhere. From 2059, the redistribution absorption rate declined from 91.9% to 33.6% in 2070, leaving 7.1 Mt unabsorbed within the coupled system and therefore classified as an outflow to other sectors. This decline reflects demand saturation within the system rather than weaker redistribution.

## Cross-sector steel circularity under alternative scenarios

We evaluated three representative scenarios: LRE combines Low building-sector net steel outflow, Low vehicle-sector net steel outflow, and Low quality compatibility; BAU combines the corresponding BAU levels; and HRE combines High levels across all three dimensions. Regarding aggregate balance (see Figures 4A and 4B), secondary steel availability alone does not determine circularity. Under BAU in 2070, the system generated 53.0 Mt of secondary steel, 0.9 Mt more than its total demand of 52.1 Mt. Nevertheless, only 45.9 Mt was allocated within the two modeled sectors; 7.1 Mt remained unabsorbed and was therefore classified as an outflow to other sectors, while 6.2 Mt of external steel remained necessary. Secondary steel thus supplied 88.2% of demand, and 86.6% of the generated secondary steel was retained. Of the internally utilized secondary steel, 35.5 Mt (77.2%) was allocated through B–B and vehicle-to-vehicle (V–V) closed-loop pathways and 10.5 Mt (22.8%) through B–V and V–B open-loop pathways. These open-loop flows (Figure 4A) exceed the nationally aggregated allocation potentials reported earlier (Figure S3), because the final allocated flows account for province-level matching and interprovincial redistribution, preserving provincial surplus–deficit combinations that would otherwise offset each other when aggregated nationally.

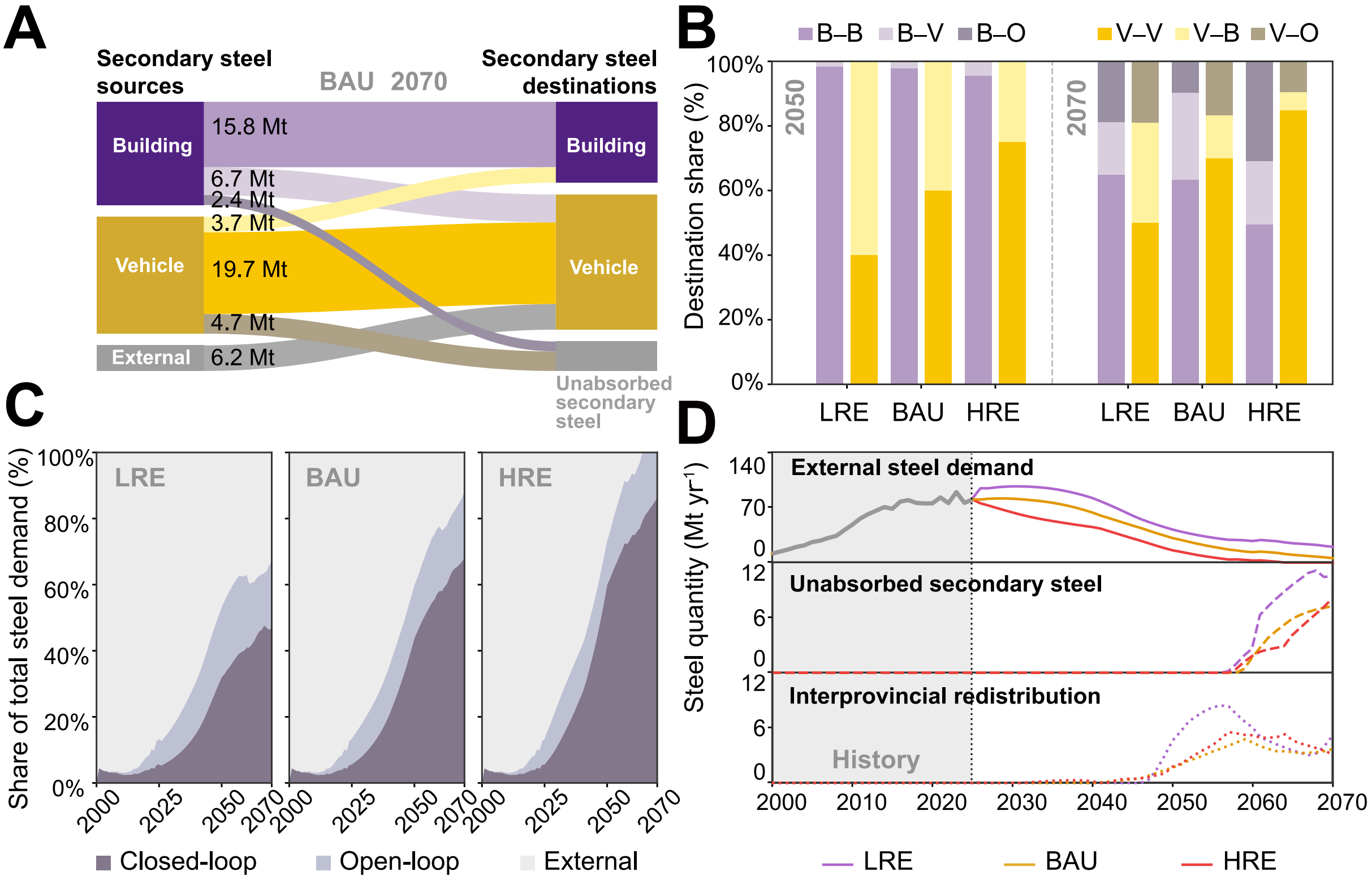

**Figure 4.** Scenario-dependent steel allocation and system-wide circularity in China’s building–vehicle system: (A) final province-resolved steel allocation pathways under BAU in 2070; (B) secondary steel destinations under the LRE, BAU, and HRE scenarios in 2050 and 2070; (C) closed-loop, open-loop, and external steel shares, 2000–2070; and (D) external demand, secondary steel outflows, and interprovincial redistribution under the three scenarios, 2000–2070. **Note:** B–O and V–O denote unabsorbed secondary steel classified as outflows from the modeled building–vehicle system. LRE (B1V1Q1), BAU (B2V2Q2), and HRE (B3V3Q3) represent the low-resource-efficiency, business-as-usual, and high-resource-efficiency scenarios, respectively, defined by combinations of sectoral net secondary steel outflow trajectories and quality compatibility. Among these three representative scenarios, HRE yields the lowest

cumulative steel demand (4,634 Mt), whereas LRE yields the highest (6,263 Mt) over 2000–2070 (Table S1).

Across the three scenarios (see Figures 4C and 4D), the same mismatch between secondary steel availability and effective utilization appeared. In 2070, external steel dependence decreased from 32.9% under LRE to 11.8% under BAU and to zero under HRE, while the open-loop share of internally utilized steel decreased from 29.7% to 22.8% and 13.5%. Under LRE, 21.8 Mt of external steel was still required even though 10.4 Mt of secondary steel left the system, and total secondary steel generation was 11.4 Mt below demand. Under HRE, external demand fell to zero from 2064, yet 7.9 Mt remained unabsorbed within the modeled building–vehicle system in 2070 and was therefore classified as an outflow to other sectors. Modeled redistribution potential in 2070 was highest under LRE (5.1 Mt), followed by BAU (3.6 Mt) and HRE (3.0 Mt), so higher utilization does not require greater redistribution. Redistribution emerged roughly two decades before secondary steel began to leave the system, indicating that spatial mismatch precedes system-wide surplus. While the main text focuses on the three representative scenarios, cumulative steel demand, secondary steel utilization, and external primary steel requirements across all 27 integrated scenarios are reported in Table S1 of the Supplemental Information.

# DISCUSSION

In this section, we evaluate the stock–flow projections and their robustness, examine how quality compatibility affects the occurrence and timing of the cross-sector allocation crossover, synthesize the implications for effective circularity, assess energy and GHG savings, and discuss policy implications and limitations.

## Evaluation of stock–flow projections

The stock projections were evaluated using historical temporal holdout tests and benchmarked against previous studies (Tables S2–S3 and Figures S4–S5). The projected stock–turnover patterns were generally preserved under alternative parameter settings (Figures S6 and S7). For buildings, changing per capita floor area assumptions by ±10% altered cumulative new construction during 2025–2070 by approximately −13.4% to +13.6%, but affected cumulative demolition by only about ±1.2%. Building lifetime and renovation rate primarily affected turnover: cumulative demolition varied by −11.7% to +5.9%, while its peak remained within 2045–2051. Changes in structural composition had negligible effects on aggregate floor-area trajectories. For vehicles, demand trajectories were the dominant determinant of the 2070 vehicle stock, producing changes of −11.5% to +14.7%. Alternative lifetime assumptions changed the realized vehicle stock by approximately ±9%, whereas electric-vehicle penetration affected it by less than 2%.

One-at-a-time sensitivity tests further varied building steel intensity, vehicle weight, steel share, collection rate, sorting efficiency, and steelmaking yield, and traced their effects on cumulative steel flows and recoverable secondary steel supply (Figures S8 and S9). These parameters affected the magnitudes of projected inflows, outflows, and recoverable resources but did not alter the underlying stock–turnover trajectories from which the shifts in sectoral supplier and recipient roles arise. Overall, the projected stock–turnover patterns were broadly preserved under the tested one-at-a-time parameter variations.

## Robustness of the cross-sector allocation crossover to quality compatibility

Because the cross-sector coefficients represent technical eligibility bounds rather than observed steel grades, alloy contents, or copper contamination, we tested the sensitivity of the cross-sector allocation crossover to quality compatibility. We independently varied the 2070 B–V and V–V compatibility coefficients from 20% to 100% in 10% increments while retaining the BAU trajectory shape (Figures 5A and 5B), and extended the analysis to all 27 integrated scenarios (Figure 5C and Figure S10).

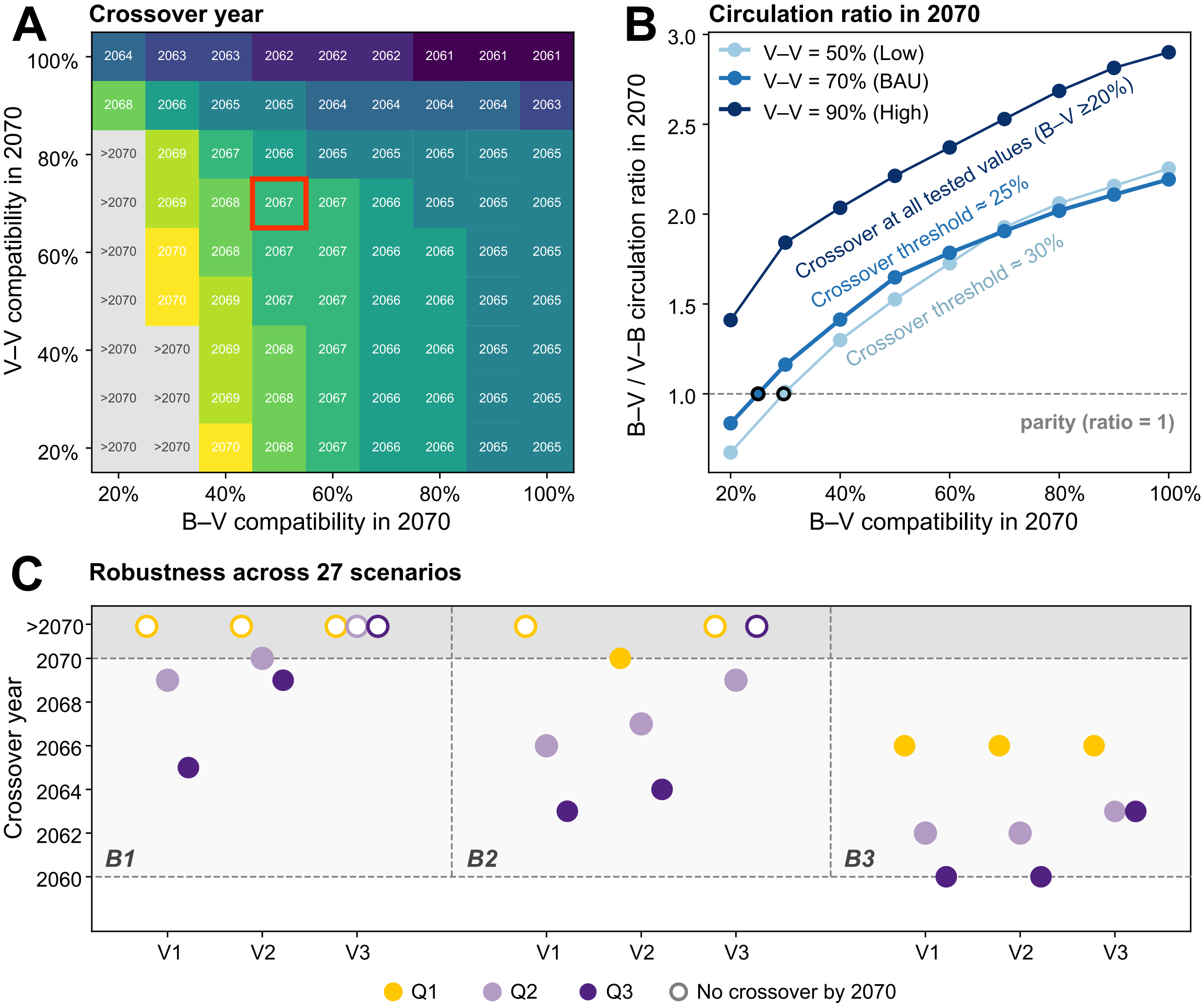

**Figure 5.** Robustness of the province-resolved cross-sector allocation crossover to quality compatibility: (A) crossover year under alternative B–V and V–V quality-compatibility coefficients; the red outline indicates the BAU setting; (B) B–V/V–B allocation potential ratio in 2070; the dashed line indicates parity; (C) crossover year across 27 combinations of building pathways, vehicle pathways, and quality compatibility. “>2070” indicates no crossover within the modeling horizon. **Note:** B, V, and Q denote the building-sector net steel outflow, vehicle-sector net steel outflow, and secondary steel quality-compatibility dimensions, respectively. Scenario codes follow the B–V–Q order, with numerical suffixes 1, 2, and 3 representing Low, BAU, and High levels, respectively.

Quality compatibility affected whether and when the cross-sector allocation crossover occurred. Under the BAU setting, the province-resolved crossover occurred in 2067 (Figure 5A, red outline), one year earlier than the nationally aggregated crossover in 2068 (Figure S3). This difference reflects the accounting scale: the nationally aggregated estimate is calculated before province-level supply–demand matching, whereas the province-resolved estimate retains provincial matching and captures the resulting supply–demand differences. B–V compatibility emerged as the controlling parameter. When V–V compatibility remained at its 2070 BAU level of 70%, parity between B–V and V–B allocation potential occurred at approximately 25% B–V compatibility. Higher V–V compatibility facilitated the crossover by increasing V–V closed-loop allocation and reducing the remaining V–B potential. A province-resolved crossover occurred by 2070 in 19 of the 27 scenarios, with a median crossover year (the first year after which B–V potential remains greater than V–B potential through 2070) of 2066 among these cases. The building pathway exerted the strongest influence: higher building net outflows increased the likelihood of a crossover, whereas higher vehicle net outflows and lower quality compatibility delayed or prevented it. In scenarios without a crossover by 2070, B–V potential still reached 40–99% of V–B potential by 2070. Shifting compatibility improvements 10 years earlier or later had little effect on the crossover year, whereas no crossover occurred when compatibility remained at its 2025 level. The occurrence of the crossover is therefore conditional on continued quality improvement and the future building pathway, while the broader shift from early V–B dominance toward increasing B–V potential remains robust within the tested ranges. Steel-grade and alloy-level validation remains necessary, particularly for the technically demanding B–V pathway.

## From secondary steel abundance to effective circularity

The changing direction of cross-sector allocation reflects asynchronous stock transitions rather than fixed sectoral roles. Under BAU, as building demand declines and demolition releases more steel, buildings gradually shift from secondary steel sinks to potential suppliers, while vehicles remain net recipients through 2070. Cross-sector circulation is therefore development-stage dependent, with its direction evolving as product stocks mature at different rates.

More importantly, aggregate secondary steel abundance does not guarantee circular self-sufficiency. Under BAU in 2070, secondary steel generation exceeds total demand, yet external steel remains necessary because available supply does not fully match demand in quality, location, and application. Effective circularity therefore depends not only on how much secondary steel is generated, but also on whether it can be matched to quality-compatible demand across sectors and regions.

## Energy and GHG savings from secondary steel circulation

Figure 6 compares the final energy demand and GHG emissions of the modeled steel circulation system in 2070 with an all-primary reference case in which total steel demand is met entirely by primary steel. The circulation system comprises closed-loop, cross-sector, and interprovincial pathways, residual primary steel, and additional interprovincial road transport. We quantified the savings under the LRE, BAU, and HRE scenarios and attributed them to individual pathways and to transport burdens.

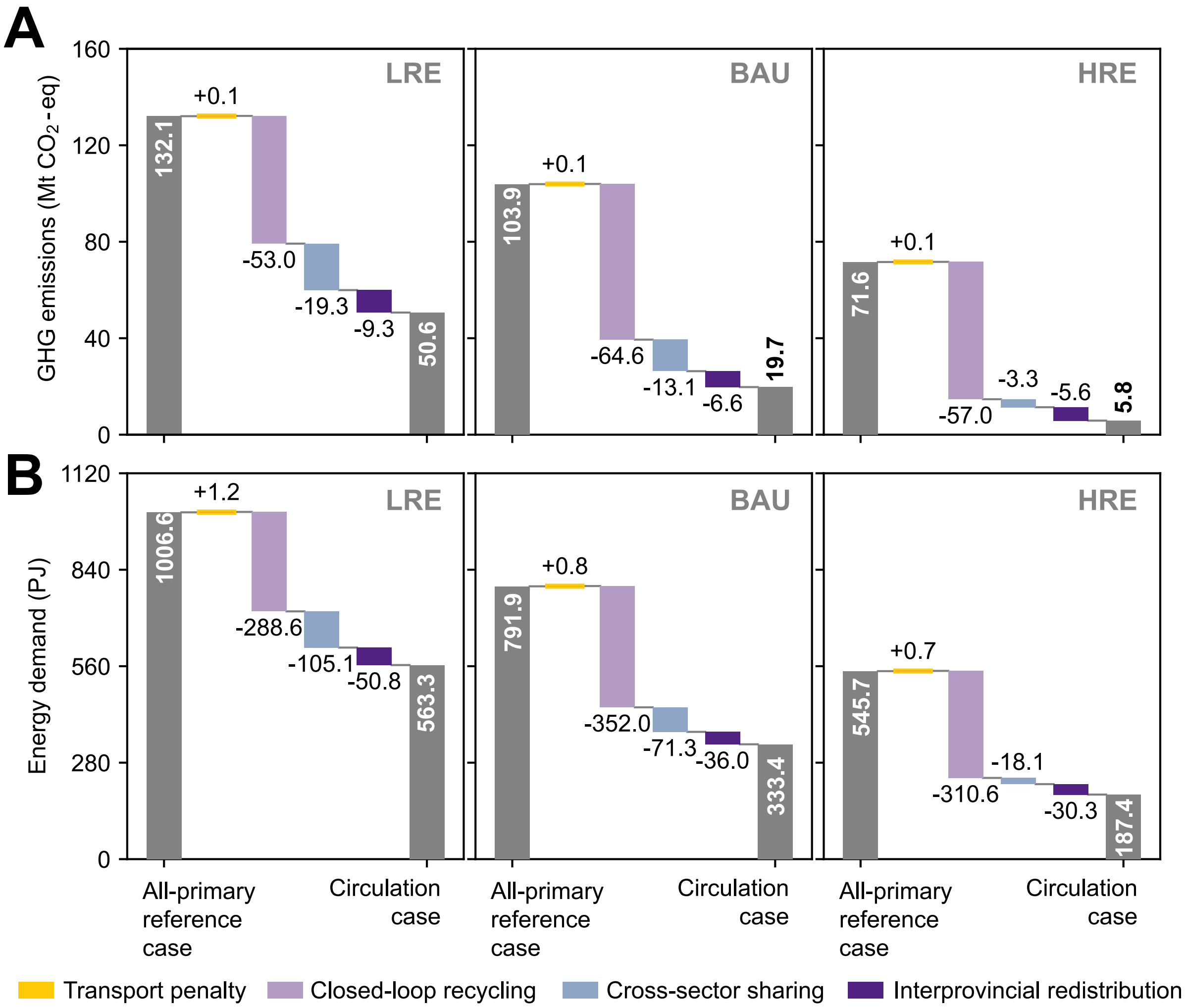

**Figure 6.** GHG emissions and final energy demand of the all-primary reference and secondary steel circulation cases under the LRE, BAU, and HRE scenarios in 2070: (A) GHG emissions; (B) final energy demand.

Relative to the corresponding all-primary reference cases, GHG emissions would decrease by 61.7%, 81.0%, and 91.9% under the LRE, BAU, and HRE scenarios, respectively, while energy demand would decrease by 44.0%, 57.9%, and 65.7%. The larger GHG reductions reflect both the lower energy intensity of secondary steel production and the progressive decarbonization of its electricity supply. Province-specific GHG intensities were used to capture differences in the grid emission factors of receiving provinces (Figure S11). BAU would yield the largest absolute reductions, 84.2 Mt of carbon dioxide equivalent ($CO_2$-eq) and 458.5 petajoules (PJ), whereas HRE would achieve the greatest relative reductions because a larger share of demand is met by secondary steel. The 91.9% reduction under HRE depends on external steel demand falling to zero and on the assumed grid decarbonization, representing an upper-bound mitigation potential within the modeled steel-production and redistribution boundary.

Regarding pathway contributions, the composition of savings would differ across scenarios. Closed-loop recycling would be the dominant contributor, accounting for 64.9%, 76.6%, and 86.5% of gross production-related GHG reductions under LRE, BAU, and HRE, respectively. Energy savings would show nearly identical shares, because both benefits are driven mainly by the quantity of primary steel displaced. In contrast, the contribution of cross-sector sharing would decline from 23.6% under LRE to 15.5% under BAU and 5.0% under HRE, because improved quality compatibility enables more secondary steel to remain within its sector of origin. Cross-sector allocation therefore complements closed-loop recycling by absorbing steel that cannot be reused within its original sector. Interprovincial redistribution would contribute a smaller but persistent share of 11.4%, 7.8%, and 8.4% across the three scenarios. Because these pathways are applied sequentially, their attributed shares should not be interpreted as independent marginal effects.

Additional road freight would offset only approximately 0.1% of gross GHG savings and 0.2–0.3% of gross energy savings, indicating that wider geographic matching does not materially erode the benefits of primary steel substitution. These estimates assume constant diesel-freight intensities through 2070 and therefore exclude future transport electrification and efficiency improvements, which could further reduce the relative transport burden.

### Policy implications and limitations

These findings could be translated into practice by piloting quality-graded scrap collection and cross-sector matching in provinces with early surpluses, then scaling them through national standards and an information platform for secondary steel (see Supplemental Note S3).

Three limitations remain. First, the framework excluded economic costs, including collection, sorting, processing, transport, and coordination costs and the prices of scrap, primary steel, electricity, and freight, so the cost-effectiveness of technically feasible pathways was not assessed. Future work should integrate these costs into a system-wide cost–benefit optimization. Second, the framework quantified technical potential under a prescribed allocation hierarchy and did not represent the market mechanisms through which circulation would be realized, such as scrap pricing, enterprise incentives, and trade. Future work should examine how market-based instruments could translate this potential into actual flows. Third, the quality-compatibility coefficients represent technical eligibility proxies rather than grade-specific metallurgical constraints, while regional processing and steelmaking capacities were not explicitly constrained. Future work should incorporate grade-resolved material properties and regional capacity constraints.

## CONCLUSIONS

Using a province-resolved dynamic material flow framework covering 30 Chinese provinces from 2000 to 2070, we assessed quality-constrained secondary steel allocation between urban residential buildings and private passenger vehicles under 27 scenarios. Our key findings and associated implications are summarized below.

- **The building sector would shift from a national secondary steel deficit of 61.8 Mt in 2025**

**to a surplus of 5.4 Mt in 2070, whereas the vehicle sector would remain a net sink with a deficit of 4.4 Mt, causing the dominant direction of nationally aggregated cross-sector allocation potential to shift from V–B to B–V around 2068 under BAU.** V–B potential would dominate for most of the study period and would peak at approximately 13.7 Mt $yr^{-1}$ around 2043, while B–V potential would subsequently increase as building steel demand declines and demolition releases more EoL steel. Sectoral roles are therefore time-dependent, while the occurrence and timing of the cross-sector allocation crossover depend on future stock pathways and quality compatibility, highlighting the need for forward-looking cross-sector coordination.

- **Modeled interprovincial redistribution potential would increase from 1.6 Mt in 2050 to 3.6 Mt in 2070, reducing external steel dependence from 18.6% to 11.8% under BAU, yet 6.2 Mt of external steel would remain necessary even when secondary steel generation reaches 53.0 Mt and exceeds total demand of 52.1 Mt.** Meanwhile, 7.1 Mt of secondary steel could not be absorbed within the modeled sectors because available supply does not fully match demand in quality, location, and application. These findings demonstrate that aggregate secondary steel abundance does not ensure circular self-sufficiency, underscoring the importance of quality-compatible allocation and coordinated interprovincial redistribution.

- **Relative to the corresponding all-primary reference cases, secondary steel circulation would reduce modeled final energy demand by 44.0–65.7% and GHG emissions by 61.7–91.9% in 2070, with BAU achieving absolute savings of 458.5 PJ and 84.2 Mt $CO_2$-eq.** Closed-loop recycling would contribute 64.9–86.5% of gross production-related GHG reductions, while cross-sector sharing and interprovincial redistribution would provide complementary benefits by utilizing secondary steel that cannot be reabsorbed locally or within its sector of origin. The minor transport burden further confirms that wider geographic matching does not materially erode these benefits, underscoring that quality-preserving recovery, regional coordination, and supportive market mechanisms are critical for realizing the modeled mitigation potential.

More broadly, these findings demonstrate that effective steel circularity requires aligning asynchronous stock transitions with quality-compatible and spatially coordinated allocation, offering transferable insights for economies at different stages of material-stock maturation.

# EXPERIMENTAL PROCEDURES

## Resources availability

### *Lead contact*

Requests for further information and resources should be directed to and will be fulfilled by the lead contact, Dr. Minda Ma (minda.ma@cqu.edu.cn).

### *Data and code availability*

Any additional information required to reanalyze the data reported in this paper is available from the lead contact upon request.

### *Materials availability*

This study did not generate new unique materials.

## Dynamic stock and material flow modeling

We developed a province-resolved dynamic material flow framework to quantify steel stocks and flows in China’s urban residential buildings and private passenger vehicles across 30 of the 31 provincial-level regions of mainland China (excluding Tibet) from 2000 to 2070. The two sectors were disaggregated into product categories with distinct stock trajectories, service lives, and steel intensities (see Supplemental Note S4). Using provincial socioeconomic drivers and scenario-specific ownership levels (see Tables S4–S7), we projected building stocks and vehicle demand trajectories and calculated annual product inflows, realized in-use stocks, and EoL outflows through cohort-based stock–flow accounting and Weibull lifetime distributions (see Tables S8–S11 and Supplemental Method S2). Building-stock turnover additionally incorporated scenario-specific annual renovation rates (see Table S12), while the powertrain composition of vehicle inflows reflected province-specific electric-vehicle penetration in new private passenger vehicle registrations (see

Table S13). Product flows were subsequently converted into steel inflows, in-use steel stocks, and EoL steel outflows using category- and cohort-specific steel intensities (see Tables S14–S16). This cohort-based treatment retained the steel intensity assigned in each product’s inflow year, thereby capturing historical changes in product composition and material use. Category-level results were aggregated to obtain annual sectoral and provincial steel flows. Detailed data sources are provided in Supplemental Method S3. Future uncertainty was represented by three levels (Low, BAU, and High) for each of three dimensions: building-sector net steel outflow (B), vehicle-sector net steel outflow (V), and secondary steel quality compatibility (Q). Their combinations yielded 27 integrated scenarios, coded in the B–V–Q order (e.g., B1V1Q1), with numerical suffixes 1, 2, and 3 representing Low, BAU, and High levels, respectively. Three representative combinations were selected for comparison: LRE (low resource-efficiency; B1V1Q1), BAU (business-as-usual; B2V2Q2), and HRE (high resource-efficiency; B3V3Q3). Detailed assumptions and parameter settings are provided in Supplemental Method S4.

## Secondary steel recovery and allocation

EoL steel outflows were converted into usable secondary steel by accounting for collection or demolition-stage recovery, sorting and processing efficiency, and secondary steelmaking yield (see Tables S17–S21). We then developed a sector-coupled allocation framework that sequentially assigned secondary steel to closed-loop recycling within its sector of origin, cross-sector use within the same province, and interprovincial redistribution. Each pathway was constrained by the available secondary steel supply, residual steel demand, and directional quality compatibility, particularly for secondary steel entering automotive applications (see Tables S22–S23). Interprovincial flows were determined through a three-stage lexicographic optimization that first maximized total secondary steel utilization, then minimized the downcycling of remaining vehicle-grade secondary steel to building applications, and finally minimized road transport work. Secondary steel remaining after allocation was treated as an outflow from the coupled building–vehicle system, whereas residual demand was supplied by primary steel.

### Energy and GHG accounting

Using the allocated steel flows, we developed a province-level accounting framework to quantify final energy demand and GHG emissions from primary steel production, secondary steel production, and interprovincial transport of sorted and processed steel scrap (see Supplemental Method S5). Primary and secondary steel were represented by the BF–BOF and scrap-based EAF routes, respectively, with time-varying energy and emission intensities (see Tables S24–S25). Secondary steel emission factors incorporated province-specific electricity-related emissions based on the grid emission factors of the receiving provinces.[28] Energy and GHG savings were evaluated against an all-primary-steel reference case in which the same steel demand was supplied entirely through the BF–BOF route, assuming that each tonne of secondary steel displaced an equal mass of primary steel. Savings were attributed separately to closed-loop recycling, local cross-sector allocation, and interprovincial redistribution to avoid double counting. For interprovincial pathways, road-freight energy use and emissions were deducted from gross production-related savings to obtain the net mitigation benefits. The assessment excluded the operational energy use and emissions of buildings and vehicles, downstream product manufacturing, and the additional burdens associated with scrap collection, dismantling, sorting, refining, and quality upgrading. It also did not consider hydrogen-based steelmaking,[29] carbon capture, or other emerging low-carbon primary production routes. Road-freight energy and emission intensities were held constant through 2070; consequently, potential reductions from future freight electrification and efficiency improvements[30] were not captured, and the estimated future transport burden may be conservative.

## SUPPLEMENTAL INFORMATION

The Supplemental Information provides detailed assumptions, scenario parameters, model inputs, and supporting analyses, including historical evaluation and temporal holdout testing, external benchmarking, robustness tests of the cross-sector allocation crossover, and sensitivity analyses of secondary steel quality compatibility.

## ACKNOWLEDGMENTS

The first author acknowledges the Chongqing Social Science Planning Project (No. 2026NDYB053). Contributions from Dr. Nan Zhou were supported by the Energy Demand Changes Induced by Technological 30 and the Social Innovations network, an initiative coordinated by the Research Institute of Innovative Technology for the Earth and the International Institute for Applied Systems Analysis and funded by the Ministry of Economy, Trade, and Industry, Japan.

## AUTHOR CONTRIBUTIONS

Conceptualization, J.L., M.M., and K.Y.; methodology, J.L., M.M., and K.Y.; investigation, J.L., M.M., K.Y., and N.Z.; writing—original draft, J.L. and M.M.; writing—review & editing, J.L., M.M., K.Y., and N.Z.; funding acquisition, M.M. and N.Z.; supervision, M.M., K.Y., and N.Z.

## DECLARATION OF INTERESTS

NONE.

## FIGURE TITLES AND LEGENDS

**Figure 1.** Analytical framework integrating dynamic stock–flow modeling, secondary steel circulation, and energy and GHG assessment in China’s urban residential building and private passenger vehicle sectors.

**Figure 2.** Provincial net steel balances between secondary steel supply and steel demand in China under the BAU scenario: (A–C) urban residential building sector in 2025, 2050, and 2070; and (D–F) private passenger vehicle sector in 2025, 2050, and 2070.

**Figure 3.** Interprovincial secondary steel redistribution and its contribution to system-wide circularity in China’s coupled building–vehicle system under the BAU scenario: (A) secondary steel redistribution in 2050; (B) secondary steel redistribution in 2070; (C) external steel dependence, 2000–2070; and (D) unabsorbed secondary steel outflows from the modeled system.

**Figure 4.** Scenario-dependent steel allocation and system-wide circularity in China’s building–vehicle system: (A) final province-resolved steel allocation pathways under BAU in 2070; (B) secondary steel destinations under the LRE, BAU, and HRE scenarios in 2050 and 2070; (C) closed-loop, open-loop, and external steel shares, 2000–2070; and (D) external demand, secondary steel outflows, and interprovincial redistribution under the three scenarios, 2000–2070. **Note:** B–O and V–O denote unabsorbed secondary steel classified as outflows from the modeled building–vehicle system.

**Figure 5.** Robustness of the province-resolved cross-sector allocation crossover to quality compatibility: (A) crossover year under alternative B–V and V–V quality-compatibility coefficients; the red outline indicates the BAU setting; (B) B–V/V–B allocation potential ratio in 2070; the dashed line indicates parity;

(C) crossover year across 27 combinations of building pathways, vehicle pathways, and quality compatibility. “>2070” indicates no crossover within the modeling horizon.

**Figure 6.** GHG emissions and final energy demand of the all-primary reference and secondary steel circulation cases under the LRE, BAU, and HRE scenarios in 2070: (A) GHG emissions; (B) final energy demand.

## FORMULAE AND EQUATIONS

None.

## TABLE TITLES AND LEGENDS

None.

## STANDARDIZED DATA REPORTING

None.

## SUPPLEMENTAL INFORMATION DESCRIPTION

The Supplemental Information includes one PDF file containing supplemental figures, tables, notes/methods, validation/robustness analyses, and supplemental references.